\pdfoutput=1
\RequirePackage{fix-cm}
\documentclass[12pt]{iopjournal}
\usepackage{amsmath,amssymb}
\usepackage{bm}
\usepackage[numbers,sort&compress]{natbib}

\newcommand{\tg}{\ensuremath{t_{2g}}}
\newcommand{\eg}{\ensuremath{e_g}}
\newcommand{\muB}{\ensuremath{\mu_{\mathrm{B}}}}
\newcommand{\TN}{\ensuremath{T_{\mathrm{N}}}}
\begin{document}

\articletype{Paper}

\title{Correlations, magnetism, and lattice distortion in CrN from DFT+DMFT}

\author{Tom\'as Rojas Solorzano$^{1,2,*}$\orcid{0000-0001-5745-4255} and Ruhi Thorat$^{3}$}

\affil{$^1$Centro de Investigaci\'on en Ciencia e Ingenier\'ia de Materiales (CICIMA), Universidad de Costa Rica, San Jos\'e, Costa Rica}

\affil{$^2$Sede de Occidente, Universidad de Costa Rica, San Ram\'on, Costa Rica}

\affil{$^3$Department of Physics and Astronomy, Ohio University, Athens, Ohio, USA}

\affil{$^*$Author to whom any correspondence should be addressed.}

\email{tomas.rojas\_s@ucr.ac.cr}


\begin{abstract}
Chromium nitride orders antiferromagnetically at $\TN \approx 286$~K with a cubic-to-orthorhombic ($Pnma$) distortion;
bulk samples have been described as a correlated paramagnetic insulator above \TN\ and an antiferromagnetic metal
below. To our knowledge, this is the first study of CrN by density functional theory plus dynamical mean-field theory
(DFT+DMFT). We use a Cr-$d$ Wannier model with a rotationally invariant interaction ($U = 2.0$~eV, $J = 0.94$~eV,
calibrated to the 0.7~eV optical gap) and a continuous-time quantum Monte Carlo solver. We compare cubic and
$Pnma$ structures with paramagnetic and antiferromagnetic AFM2 order from 150 to 1000~K. We find
AFM2 order only in the distorted cell: in the cubic cell a staggered seed as large as the ordered exchange splitting
relaxes to the paramagnet at 150~K ($U = 2$~eV) and at 300~K ($U = 2$ and 3~eV, and at the $Pnma$ volume), consistent
with the cancellation of nearest-neighbor exchange in the cubic AFM2 pattern. The $Pnma$ cell orders with
$m \approx 2.7\,\muB$ ($2.36\,\muB$ measured). In the $d$-only model the paramagnet is a \tg\ Mott
insulator in both structures at all temperatures studied: a pole in the \tg\ self-energy localizes the electrons, and
the gap ($\approx 0.6$~eV at the calibrated $U$) grows with $U$, remaining open for every $U$ studied (2--4.5~eV)
and nearly closing at 1.5~eV. With explicit N~$p$ states, the $U = 6$~eV insulator survives a nominal double
counting but not the fully localized limit. The ordered phase is an exchange-split insulator with coherent
majority-spin quasiparticles down to $U = 1.5$~eV; its moment is overestimated by 15--17\%, and order persists to at
least 1000~K. Single-site, one-shot DMFT captures the paramagnetic Mott state and is consistent with the
magnetic-stress picture of the ordering, but not the metallic antiferromagnet.
\end{abstract}

\section{Introduction}
\label{sec:intro}

Chromium nitride is a rocksalt transition-metal nitride in which magnetism, lattice and electronic structure are
tightly coupled. On cooling through $\TN \approx 280$--$286$~K, bulk CrN orders in the AFM2 structure, in which
ferromagnetic (110) sheets of Cr moments are stacked $\uparrow\uparrow\downarrow\downarrow$ along [110]
[figure~\ref{fig:structure}(b)], with an ordered moment of $2.36\,\muB$ per Cr~\cite{corliss1960}. At the same temperature the lattice distorts from cubic $Fm\bar{3}m$ to orthorhombic $Pnma$ in
a first-order transition~\cite{corliss1960}. Filippetti and co-workers traced this coupling to magnetic stress: in the
cubic lattice the AFM2 pattern leaves each Cr with as many parallel as antiparallel nearest neighbors
[figure~\ref{fig:structure}(a)], and the distortion relieves the resulting frustration~\cite{filippetti1999,filippetti2000}.

The electronic transition that accompanies the magnetic one is less settled. In bulk samples the resistivity changes
from semiconducting above \TN\ to metallic below it, and resonant photoemission was interpreted as a correlated
insulator turning into an antiferromagnetic metal~\cite{bhobe2010}. Biswas \textit{et al.} recently tied this
metal--insulator transition to the magnetic stress itself and showed that strain shifts \TN~\cite{biswas2023}. Epitaxial
films behave differently. The structural and metal--insulator transitions are suppressed or modified by the substrate~\cite{inumaru2007,
zhang2011,alam2017}, and recent films on MgO(001) stay metallic through an antiferromagnetic transition at 223~K with no
detectable structural change~\cite{xu2026}. Optical measurements on cubic films give a gap of about
0.7~eV~\cite{gall2002}, much larger than the $\sim 70$~meV transport gap obtained from the activated
resistivity of bulk samples above \TN~\cite{bhobe2010}. More recent epitaxial films give intermediate values: interband
transitions at about 0.35 and 0.60~eV in ellipsometry~\cite{dinh2026optics}, and electrical band gaps of 0.15
and 0.50~eV from the intrinsic carrier density in Hall measurements up to 920~K~\cite{dinh2026transport}. Infrared spectroscopy has followed the magnetostructural
transition as well~\cite{ebadallah2016}.

First-principles work has so far relied on static treatments of correlation: density functional theory (DFT) plus a
Hubbard $U$ (DFT+$U$) in ordered cells~\cite{herwadkar2009,botana2012,zhou2014,rojas2017,rojas2018}, disordered local moments for the paramagnet
\cite{alling2010}, and quasiparticle self-consistent $GW$~\cite{cheiwchanchamnangij2020}. These calculations describe
CrN as a borderline Mott insulator~\cite{herwadkar2009}. However, a static description cannot represent a paramagnetic
Mott insulator without imposing disordered moments, and it cannot separate local dynamical correlations from the
effect of long-range order. Disordered-local-moment calculations~\cite{alling2010}, for example, model the paramagnet
with static, randomly oriented moments whose size is fixed; dynamical mean-field theory (DMFT) instead obtains the local
moment and the gap from the
same frequency-dependent self-energy. DMFT~\cite{georges1996,kotliar2006} combined with DFT addresses exactly this
question. To our knowledge, no DFT+DMFT study of CrN has been reported.

Here we apply single-site DFT+DMFT to CrN in both the cubic and the $Pnma$ structure, in the paramagnetic (PM) phase
and with AFM2 order, from 150 to 1000~K. We report three results. (i) AFM2 order is found only in the distorted
cell. (ii) The paramagnet is a \tg\ Mott insulator in both structures. (iii) The ordered phase is an exchange-split
insulator, not the metal seen in experiment. The calculation therefore reproduces the paramagnetic insulator, is consistent with the
magnetic-stress picture of the ordering, and isolates the metallic antiferromagnet as physics beyond the present single-site
treatment.

\section{Method}
\label{sec:method}

\subsection{DFT and Wannier model}

\begin{figure}
\centering
\includegraphics[width=0.6\textwidth]{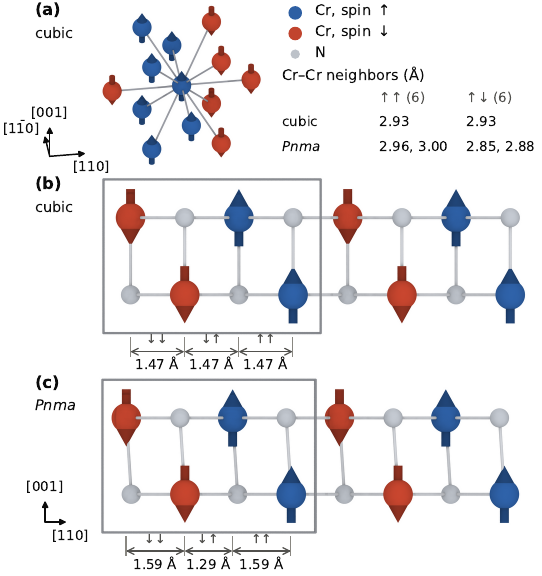}
\caption{\label{fig:structure}
AFM2 order in the cells used here: Cr with spin up (blue) and down (red), N (gray). (a)~One Cr and its twelve Cr
nearest neighbors in the cubic cell, six parallel and six antiparallel; the table lists the Cr--Cr distances in the
cubic and the experimental $Pnma$ structures. (b)~Cubic and (c)~$Pnma$ cell blocks viewed along [1$\bar{1}$0] at the
same scale: ferromagnetic (110) sheets stacked $\uparrow\uparrow\downarrow\downarrow$ along [110], with the spacing
of successive Cr sheets. The rectangle outlines the four-formula-unit cell. The calculations include no spin--orbit
coupling, so the spins are drawn along [001] only for readability. Rendered with OVITO~\cite{stukowski2010}.}
\end{figure}

DFT calculations were performed with Quantum ESPRESSO~\cite{giannozzi2009,giannozzi2017} in the non-spin-polarized
generalized gradient approximation (PBE)~\cite{perdew1996}, with ultrasoft pseudopotentials from
pslibrary~\cite{dalcorso2014} (Cr.pbe-spn-rrkjus\_psl.1.0.0 and N.pbe-n-rrkjus\_psl.1.0.0), cutoffs of 60~Ry (wave
functions) and 480~Ry (charge density), an $8 \times 16 \times 12$ Monkhorst--Pack mesh in the four-formula-unit cell and
Marzari--Vanderbilt smearing of 0.02~Ry. We used the experimental
structures throughout. The cubic cell ($a_0 = 4.148$~\AA~\cite{rivadulla2009}) is written in the four-formula-unit $Pnma$
setting, so that both structures share the same cell and AFM2 sublattices
(figure~\ref{fig:structure}). In $Pnma$ the sublattices are assigned so that the more closely spaced pair of (110) Cr
sheets (1.29~\AA) is antiparallel [figure~\ref{fig:structure}(c)]. The $Pnma$ cell has $a = 5.757$, $b = 2.964$
and $c = 4.134$~\AA, with Cr at $(x, \frac14, \frac14)$, $x = 0.13773$, and N at $(x, \frac14, \frac34)$, $x = 0.11465$, plus
the symmetry-related sites~\cite{corliss1960}. As a control for volume, we
also used a cubic cell with $a_0 = 4.1319$~\AA, which has the volume of the $Pnma$ cell.

The correlated subspace consists of five Cr-$d$ Wannier functions per Cr, 20 per cell, obtained by projection without maximal localization~\cite{marzari2012,pizzi2020} (Cr $d$ projections with
$z \parallel [001]$ and $x \parallel [110]$ of the octahedral frame; disentanglement converged to $10^{-10}$ within 2000
iterations). The outer window is $[E_F - 5, E_F + 8]$~eV and the frozen window
$[E_F - 1.5, E_F + 5]$~eV. The latter excludes the N-$p$ manifold, whose top lies at $-1.9$~eV. Projected rather than
maximally localized functions were used because maximal localization in this window gave complex functions that were
not equivalent on symmetry-related sites of the cubic cell; the projected functions are real and symmetry adapted.
The DMFT lattice sums used a $12 \times 24 \times 18$ $k$ mesh; a coarser mesh broke the cubic \tg\ degeneracy at the
meV level. The model holds 12 $d$ electrons per cell ($d^3$ per Cr). For the test of section~\ref{sec:dp} we also built a
$d+p$ model with 32 projected Wannier functions per cell (Cr $d$ and N $p$) in the window $[E_F - 9.5, E_F + 5.2]$~eV,
all of it frozen. Its $d$ functions are much more compact, with spreads of 0.66~\AA$^2$ against 1.8--2.2~\AA$^2$ in the
$d$-only model.

\subsection{Interaction and double counting}

On each Cr site we used the full rotationally invariant Slater interaction with $F^0 = U$, $F^2 + F^4 = 14J$ and
$F^4/F^2 = 0.63$, expressed in the Wannier basis. $J = 0.94$~eV is the value used in our earlier DFT+$U$
work~\cite{rojas2017}. Within the \tg\ subshell these parameters correspond, at $U = 2$~eV, to Kanamori parameters
$U_K \approx 3.1$~eV, $J_K \approx 0.73$~eV and $U' = U_K - 2J_K \approx 1.6$~eV ($J_K/U_K \approx 0.24$). $U$ was not computed. Instead, we scanned $U$ from 1.5 to 4.5~eV in the cubic paramagnet at
300~K (section~\ref{sec:pm}) and chose $U = 2.0$~eV, which reproduces the 0.7~eV optical gap of cubic
films~\cite{gall2002}. The gap at $U = 2$ is therefore a calibration, not a prediction. Even as a Kanamori parameter ($U_K \approx 3.1$~eV) this interaction is smaller than the $U \approx 4.5$~eV obtained
from Cr $2p$--$3d$ resonant photoemission~\cite{bhobe2010}. That value is an
atomic-like two-hole Coulomb energy, whereas ours is the screened interaction among the comparatively extended
$d$-like Wannier orbitals of a $d$-only model. At $U = 4.5$~eV the paramagnetic gap would be 3.3~eV
(section~\ref{sec:pm}), far above both experimental scales. The claims below rest on
the character of the states and on their robustness to $U$, $J$ and temperature. We used the fully localized limit (FLL) double counting (DC)~\cite{anisimov1993,czyzyk1994}. In the $d$-only model every DC scheme amounts to a uniform
shift of the $d$ levels, which the chemical potential absorbs, so the choice is immaterial there. In the AFM2 runs the
DC is evaluated from the spin-averaged occupation, so this holds there as well. In the $d+p$ model the choice matters;
there we used $J = 0.94$~eV and either FLL evaluated at the DFT occupancy $n_d^{\mathrm{DFT}} = 4.51$ or a nominal DC at
$n_d = 3$ (section~\ref{sec:dp}).

\subsection{DMFT}

We solved single-site DFT+DMFT~\cite{georges1996,kotliar2006} for each of the four Cr sites in the cell (related by
symmetry), without charge self-consistency, using TRIQS~\cite{parcollet2015}, TRIQS/DFTTools~\cite{aichhorn2016} and
solid\_dmft~\cite{merkel2022} (TRIQS 3.3.2, DFTTools 3.3.1, solid\_dmft 3.3.5). The impurity problems were solved with the
hybridization-expansion continuous-time quantum Monte Carlo solver (CTHYB 3.3.0)~\cite{werner2006,gull2011,seth2016}.
Off-diagonal elements of the local density matrix below $10^{-3}$ were neglected in the crystal-field eigenbasis (the real
eigenbasis of the local Hamiltonian, aligned within degenerate levels), so the solver blocks were diagonal; only the
$Pnma$ paramagnet at 300~K kept one $2\times2$ \tg--\eg\ block. We used 10--54~million measurement cycles per iteration,
increasing with $\beta$. The warm-up was 10\,000 cycles per Markov chain by default, 240\,000 for the seeded runs (cubic AFM2; $Pnma$ AFM2 at 800 and
1000~K and at $U = 1.5$~eV, 300~K) and 840\,000 for the ordered runs at 150~K with $U = 2$ and 1.5~eV. At 150~K the short warm-up biased the moment low: re-solving one iteration from the same input gave
2.28--2.43~\muB\ with 10\,000 cycles and 2.71~\muB\ with 840\,000. The same test showed no bias in the 150~K
paramagnet. The $U = 3$~eV ordered check at 150~K used the default warm-up, so its moment (2.79~\muB) is a lower bound. Each analysis window was checked for stationarity by comparing its first and second halves.

In AFM2 runs the self-energy of one sublattice was seeded with a staggered splitting, and the other sublattice was its
spin-flipped copy. For the cubic AFM2 runs we lifted the default block structure, which enforces cubic site symmetry
on the impurity, so that the impurity is free to break it.

Each run proceeded in two stages. First, $\mu$ was converged by root finding at fixed $N = 12$, and five sampling
iterations followed. Then $\mu$ was fixed at the mean of those five and the run continued for 17 iterations, of which the
last 15 were analyzed. In the paramagnetic production windows the first-stage $\mu$ search was undamped; an
earlier, damped version left $N - 12 = 0.10$--$0.17$ (supplementary material, table~S1). These windows hold
$N - 12 = 0.03$--$0.09$ electrons per cell, the ordered ones 0.00--0.04. Part of this residual is \eg-tail
occupation that disappears when $\mu$ is placed mid-gap (section~\ref{sec:pm}). Several follow-up windows were run as fixed-$\mu$ continuations at a
prescribed $\mu$, described where they are used. Among them, the 400~K ordered point is a continuation at
$\mu = -0.95$~eV, the value of its neighbors; the original window, at $\mu = -0.65$~eV, gave a 0.72--0.80~eV gap
(table~S3).

\subsection{Analysis}

Real-frequency spectra $A(\omega)$ were obtained from the binned impurity $G(\tau)$, averaged over the analysis
window, by maximum-entropy (MaxEnt) continuation~\cite{jarrell1996,kraberger2017}. The iteration-to-iteration spread,
corrected for autocorrelation, set the MaxEnt error weights. Band edges are quoted for two analyzers (Chi2Curvature and
Classic); the figures show Chi2Curvature spectra. We define the charge gap from band edges: within each orbital group and spin channel, an
edge is where $A(\omega)$ reaches 10\% of that group's own maximum, and the gap runs from the highest occupied edge to
the lowest empty edge. We quote the range spanned by the two analyzers. As a continuation-free measure we use
$-\beta G(\beta/2)/\pi$, a thermal average of $A(\omega)$ within $\sim k_BT$ of $\mu$. To characterize the self-energy we fitted its real and imaginary parts at the lowest four Matsubara frequencies (eight data, four parameters) with two forms: a
Fermi liquid, $\Sigma(i\omega_n) \approx \Sigma_0 + a\,\omega_n^2 - i(\Gamma + b\,\omega_n)$ with $Z = 1/(1+b)$, and a
single pole, $\Sigma(i\omega_n) = \Sigma_0 + G_2/(i\omega_n - \omega_p + i\delta)$, with $\omega_p$ measured from $\mu$.
We compared their $\chi^2$, weighted by the iteration-to-iteration standard error, and checked that the preference does
not change with six frequencies. We call a channel Mott-localized when the pole form is preferred with
$G_2 > 0.5$~eV$^2$ and $|\omega_p| < 1.5$~eV. In coherent channels the pole form also fits, but it degenerates into a
weak or distant pole equivalent to a Fermi liquid, and we report $Z$.

For the $U = 2$ paramagnet and the $d+p$ model we also tested for a gap self-consistently, by comparing windows run at
different fixed $\mu$: in a gap the electron number $N(\mu)$ is flat. Other runs are characterized by their band edges
and weight at $\mu$.

The job, analysis and plotting scripts were written and run with an AI coding agent, Claude Code (Anthropic), under the
authors' direction. The authors checked the inputs, the convergence diagnostics and the extracted quantities against the
DMFT output (see Acknowledgments).

\section{Results}
\label{sec:results}

\begin{figure}
\centering
\includegraphics[width=\textwidth]{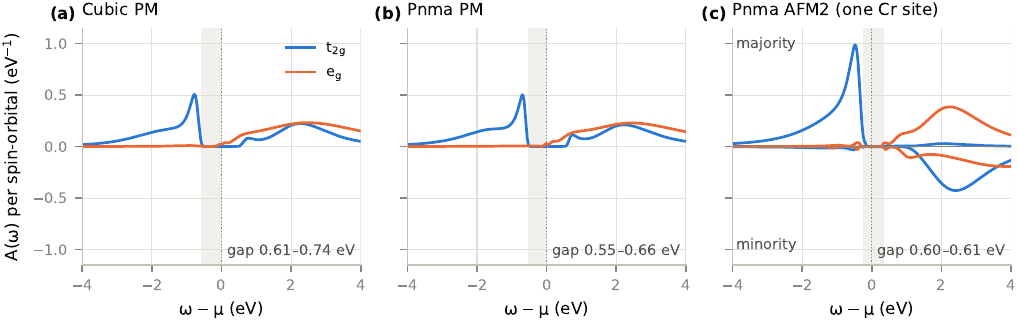}
\caption{\label{fig:spectra}
Local spectral functions at 300~K ($U = 2.0$, $J = 0.94$~eV), per spin-orbital, averaged over the \tg-like (blue) and
\eg-like (orange) orbitals.
(a)~Cubic paramagnet. (b)~$Pnma$ paramagnet. (c)~$Pnma$ AFM2, one Cr site, with majority spin up and minority spin
mirrored down. The shading marks the band-edge gap (Chi2Curvature analyzer). The quoted range spans the two MaxEnt
analyzers.}
\end{figure}

\subsection{Paramagnetic phase: a \tg\ Mott insulator}
\label{sec:pm}

Figure~\ref{fig:spectra}(a,b) shows the paramagnetic spectra at 300~K. In both structures the \tg\ weight is split
into a lower Hubbard band peaking at $\approx -0.8$~eV and an upper band spread over 1--3~eV, with negligible \tg\ weight at the Fermi level. The \eg\ states are nearly empty: their occupation is 0.016 per spin-orbital, and they form a broad
band centered at $+2.3$~eV. The band-edge gap is 0.61--0.74~eV in the cubic cell and 0.55--0.66~eV in $Pnma$. The
distortion thus changes the paramagnetic spectrum little: the gap shifts by at most 0.1~eV.

\begin{figure}
\centering
\includegraphics[width=0.55\textwidth]{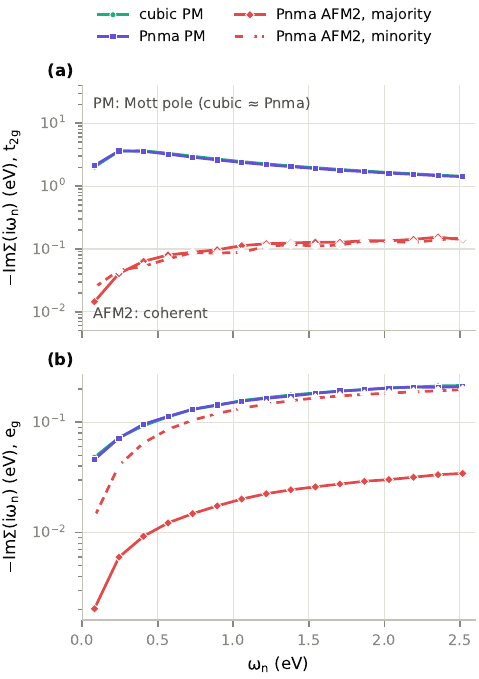}
\caption{\label{fig:sigma}
$-\mathrm{Im}\,\Sigma(i\omega_n)$ at 300~K for (a)~the \tg\ and (b)~the \eg\ orbitals: paramagnetic cubic (green) and
$Pnma$ (violet), which nearly coincide, and the majority (solid) and minority (dashed) channels of $Pnma$ AFM2
(red). The paramagnetic \tg\ self-energy has a Mott pole; its downturn at $\omega_0$ reflects the pole's offset
$\omega_p$ from $\mu$. The ordered phase is coherent.}
\end{figure}

The self-energy identifies the state [figure~\ref{fig:sigma}(a)]. In every $U = 2$ production window of the paramagnet, cubic and $Pnma$, 150--580~K, the \tg\ self-energy
is described by a pole with $G_2 = 2.3$--$3.1$~eV$^2$ at $\omega_p = +0.31$ to $+0.47$~eV above $\mu$. Its $\chi^2$ is 28--107 times lower than that of the
Fermi-liquid form (supplementary material, table~S3). The single pole is itself a minimal
description, and its $\chi^2$ per degree of freedom grows at high temperature, where the statistical errors are
smallest. This is the Mott pole of a localized half-filled \tg\
shell. For half filling, Hund's coupling strengthens the Mott tendency~\cite{demedici2011,georges2013}. The \eg\
self-energy is Fermi-liquid-like, with $Z_{\eg} = 0.87$--$0.90$.

\begin{figure}
\centering
\includegraphics[width=0.55\textwidth]{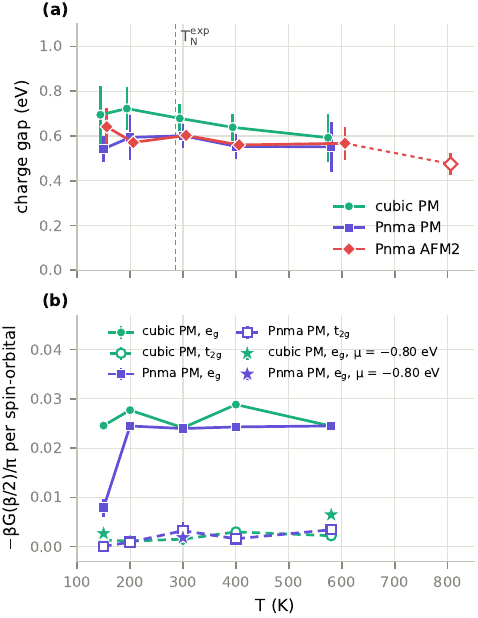}
\caption{\label{fig:gapT}
(a)~Band-edge gap versus temperature; bars span the two MaxEnt analyzers. The open marker at 800~K is a
reduced-moment AFM2 point ($m = 2.20\,\muB$). The dashed line marks the experimental \TN.
(b)~Weight at the Fermi level, $-\beta G(\beta/2)/\pi$ per spin-orbital, in the paramagnet: \eg\ (filled) and \tg\
(open) in the production windows, and \eg\ in windows continued at mid-gap $\mu = -0.80$~eV (stars). The \eg\ weight
reflects where $\mu$ sits relative to the \eg\ edge, not intrinsic metallicity; see text.}
\end{figure}

The gap is nearly temperature independent [figure~\ref{fig:gapT}(a)]. From 150 to 580~K it lies at 0.49--0.83~eV in the
cubic cell and 0.44--0.69~eV in $Pnma$, varying by at most 0.3~eV with no systematic trend. The spectra change little apart from a sharpening
of the lower Hubbard band on cooling (supplementary material, figure~S1).

The production windows carry a small \eg\ weight at $\mu$, about 0.025 per spin-orbital [figure~\ref{fig:gapT}(b)];
the exception is $Pnma$ at 150~K (0.008), where $\mu$ sits 0.14~eV deeper in the gap. We
checked whether this is metallic weight or simply a consequence of where the fixed-$\mu$ protocol places $\mu$. In these
windows $\mu$ lies within $\approx 0.1$--$0.2$~eV of the \eg\ onset. Continuing the same windows at mid-gap,
$\mu = -0.80$~eV, reduces the \eg\ weight 4--13-fold, to 0.0027, 0.0064 and 0.0018 (cubic 150 and 580~K, $Pnma$
300~K), while the electron number falls by only 0.01--0.05 per cell ($dN/d\mu \approx 0.04$--$0.18$~eV$^{-1}$), an order
of magnitude below the compressible FLL $d+p$ runs of section~\ref{sec:dp}. At 580~K the \tg\ weight rises to 0.007 as
$\mu$ approaches the thermally broadened \tg\ edge. In the cubic cell at 300~K, three self-consistent
windows give $N - 12 = +0.023 \pm 0.023$, $+0.048 \pm 0.009$ and $+0.114 \pm 0.014$ at $\mu = -0.87$, $-0.56$ and
$-0.46$~eV, respectively. $N(\mu)$ is nearly flat across most of the gap and rises only as $\mu$ approaches the \eg\ edge (supplementary
material, table~S1). The
\eg\ scattering rate also drops when $\mu$ moves away from the edge, from $\Gamma_{\eg} \approx 0.04$~eV to 0.01--0.025~eV.
The \tg\ pole, by contrast, stays within about 0.1~eV of the same absolute energy when
$\mu$ is moved, while its weight $G_2$ grows by 18--33\%. The $d$-only paramagnet
is therefore an insulator at every temperature studied.

\begin{figure}
\centering
\includegraphics[width=0.55\textwidth]{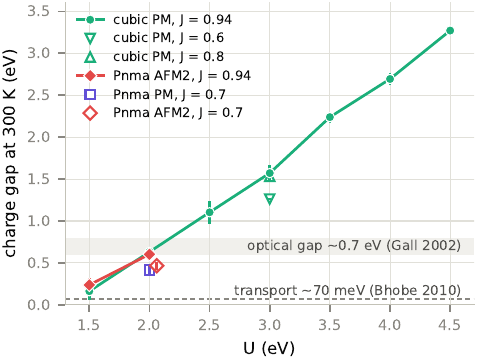}
\caption{\label{fig:gapU}
Charge gap at 300~K versus $U$ for the cubic paramagnet (green circles, $J = 0.94$~eV; triangles, $J = 0.6$ and
0.8~eV at $U = 3$) and $Pnma$ AFM2 (red diamonds). Open square and open diamond: $Pnma$ paramagnet and AFM2 at
$J = 0.7$~eV. The band marks the optical gap of cubic films~\cite{gall2002}; the dashed line marks the transport gap of
bulk samples~\cite{bhobe2010}.}
\end{figure}

The gap grows roughly linearly with $U$ (figure~\ref{fig:gapU}): it is 0.06--0.26~eV at $U = 1.5$~eV, 0.60--0.67~eV at
2.0~eV, 1.48--1.66~eV at 3.0~eV and 3.25--3.29~eV at 4.5~eV. These points come from a separate set of 300~K windows; the production window at $U = 2$ gives 0.61--0.74~eV, a difference that reflects $\mu$ placement
and lies within the analyzer systematics. If the trend continued, the gap would close near $U \approx 1.3$--1.4~eV.
The Mott state is therefore not automatic for a $d^3$ shell. It is clearly established for $U$ from 2 to 4.5~eV; at
$U = 1.5$~eV the gap is at the resolution of the continuation, although the \tg\ pole persists ($G_2 = 2.1$~eV$^2$).
Lowering $J$ weakens it, as expected for half filling~\cite{demedici2011}. At $U = 3$~eV the gap drops from 1.48--1.66
to 1.26--1.27~eV at $J = 0.6$~eV. At $U = 2$~eV and $J = 0.7$~eV the $Pnma$ paramagnet remains insulating (0.35--0.48~eV),
with a weaker pole ($G_2 = 1.7$~eV$^2$; open square in figure~\ref{fig:gapU}).

\begin{table}
\caption{\label{tab:main}
Representative windows at $U = 2.0$, $J = 0.94$~eV (AFM2 rows: $Pnma$). Here $m$ is the ordered moment, ``gap'' the band-edge gap (range
over the two analyzers), and ``\tg\ $\Sigma$'' the preferred low-frequency form: pole weight $G_2$ (eV$^2$) or
Fermi-liquid $Z$ (AFM2: majority / minority). $\Delta\Sigma \equiv \mathrm{Re}\,\Sigma_{\downarrow} - \mathrm{Re}\,\Sigma_{\uparrow}$ at $i\omega_0$ is the \tg\ spin
splitting at the lowest Matsubara frequency (at 600~K it includes the minority pole). Table~S3 in the supplementary
material lists every run.}
\centering
\begin{tabular}{llcccc}
\hline
Phase & $T$ (K) & $m$ (\muB) & gap (eV) & \tg\ $\Sigma$ & $\Delta\Sigma$ (eV) \\
\hline
PM cubic & 150 & -- & 0.57--0.83 & $G_2$ 2.34 & -- \\
PM cubic & 300 & -- & 0.61--0.74 & $G_2$ 2.66 & -- \\
PM cubic & 580 & -- & 0.49--0.70 & $G_2$ 3.09 & -- \\
PM $Pnma$ & 150 & -- & 0.48--0.60 & $G_2$ 2.52 & -- \\
PM $Pnma$ & 300 & -- & 0.55--0.66 & $G_2$ 2.53 & -- \\
PM $Pnma$ & 580 & -- & 0.44--0.66 & $G_2$ 2.91 & -- \\
AFM2 & 150 & 2.76 & 0.56--0.72 & $Z$ 0.83/0.92 & 3.57 \\
AFM2 & 300 & 2.77 & 0.60--0.61 & $Z$ 0.88/0.92 & 3.63 \\
AFM2 & 400 & 2.72 & 0.55--0.56 & $Z$ 0.89/0.93 & 3.73 \\
AFM2 & 600 & 2.55 & 0.50--0.64 & $Z$ 0.85/pole & 4.17 \\
\hline
\end{tabular}
\end{table}

\subsection{AFM2 order only in the distorted cell}
\label{sec:order}

\begin{figure}
\centering
\includegraphics[width=0.55\textwidth]{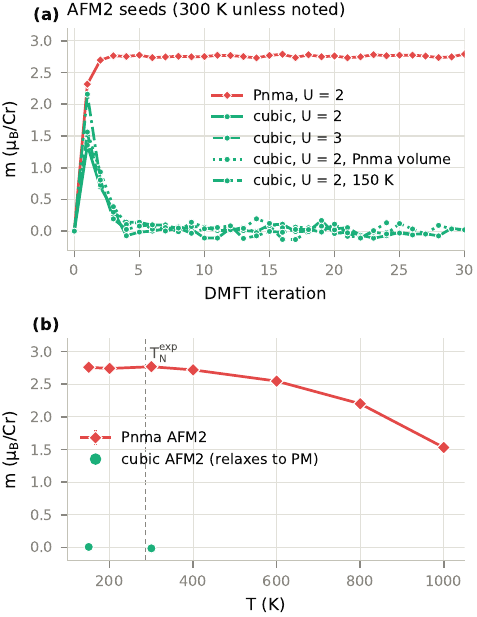}
\caption{\label{fig:moment}
(a)~Ordered moment versus DMFT iteration at 300~K, and at 150~K for one cubic run (dash-dotted). The $Pnma$ run (red)
starts from a $\pm 0.5$~eV staggered self-energy, the cubic runs (green) from $\pm 1.8$~eV, a 3.6~eV spin splitting that
matches $\Delta\Sigma$ of the converged $Pnma$ state. Shown are $U = 2$ and 3~eV and a cubic cell at the $Pnma$ volume.
Iteration~0 is recorded before the first solve.
(b)~$Pnma$ AFM2 moment versus temperature, and the relaxed cubic runs at 150 and 300~K. The dashed line marks the experimental \TN.}
\end{figure}

In the $Pnma$ cell, AFM2 order forms readily from a small staggered seed and is stable at every temperature we
computed [figure~\ref{fig:moment}(b)]. The moment is 2.76, 2.74, 2.77 and 2.72~\muB\ at 150, 200, 300 and 400~K,
constant within $\pm 0.03\,\muB$, and decreases to 2.55, 2.20 and 1.53~\muB\ at 600, 800 and 1000~K. The low-temperature moment exceeds the measured
$2.36\,\muB$~\cite{corliss1960} by 15--17\%, and order persists far above the experimental \TN. Both overestimates
are expected of a single-site, mean-field treatment of magnetism in a fixed low-temperature structure.

In the cubic cell AFM2 does not survive. We seeded it with a staggered self-energy shift of $\pm 1.8$~eV, a 3.6~eV spin
splitting that matches $\Delta\Sigma$ of the converged $Pnma$ state (table~\ref{tab:main}). The moment, 1.4--2.2~\muB\ after
the first iteration, collapses within about four iterations [figure~\ref{fig:moment}(a)]. This happens at $U = 2$ and
3~eV at 300~K, and in a cubic cell compressed to the $Pnma$ volume. It also happens at 150~K, well below the
experimental \TN, where the moment falls from 2.16 to 0.03~\muB\ in four iterations. The window moments are $-0.02 \pm 0.07$, $-0.01 \pm 0.07$,
$0.00 \pm 0.08$ and $0.01 \pm 0.07\,\muB$, respectively. Two of these runs ($U = 3$~eV at 300~K, and 150~K) ended in
the first stage with $\mu$ still drifting in the gap, so their moments come from its last 15 iterations. In all four, the solver's
block structure allowed the impurity to break cubic site symmetry. The relaxed cubic state is the paramagnetic
Mott state, with a \tg\ Mott pole in both spin channels ($G_2 = 3.3$--$6.3$~eV$^2$). We therefore find no stable AFM2 solution in
the cubic cell at 150 or 300~K, which suggests that any cubic ordering temperature in this approximation lies below
150~K, against more than 1000~K in
$Pnma$. Seed relaxation cannot exclude a metastable ordered solution, and we did not compute the free energies of the
competing solutions.

Since the volume control behaves like the cubic cell, it is the symmetry lowering, not the reduced volume, that
stabilizes the order. This is consistent with the exchange cancellation of the cubic AFM2 pattern, which has six
parallel and six antiparallel nearest neighbors, and its removal by the orthorhombic
distortion~\cite{filippetti1999,filippetti2000}, which shortens the antiparallel Cr--Cr distances to 2.85--2.88~\AA\
and lengthens the parallel ones to 2.96--3.00~\AA\ [figure~\ref{fig:structure}(a)]. We did not compute exchange constants, however. The DMFT result
shows which structure supports the order, not the size of individual couplings.

\subsection{Ordered phase: an exchange-split insulator}
\label{sec:afm}

Below the ordering transition the spectrum changes character [figure~\ref{fig:spectra}(c)]. The majority \tg\ band is
nearly full and coherent. Its self-energy is Fermi-liquid-like with $Z = 0.83$--$0.90$ and has no pole
[figure~\ref{fig:sigma}(a)]. The splitting between majority and minority is large,
$\Delta\Sigma = 3.57$--$3.73$~eV at $i\omega_0$ for $T \le 400$~K. The gap, 0.50--0.72~eV from 150 to 600~K, now separates
the majority \tg\ band from the empty \eg\ and minority states. It is an exchange-split (Slater--Hund) gap rather than
a Mott gap, and it is similar in size to the paramagnetic one.

The ordered phase stays insulating in every variation we tried. At $U = 1.5$~eV the moment is still 2.7~\muB, the
majority \tg\ states remain coherent ($Z = 0.82$--$0.88$) and the gap is 0.14--0.32~eV. A run seeded from a metallic self-energy converges to the same state. At $J = 0.7$~eV the gap is 0.42--0.51~eV. For a half-filled \tg\ shell the relevant interaction scale is $U_K + 2J_K$, so at
fixed $J = 0.94$~eV lowering $U$ from 2 to 1.5~eV reduces it only from about 4.5 to 4.0~eV; we did not vary $J$ at
$U = 1.5$~eV. When the moment is reduced thermally, the minority \tg\ channel develops a Mott pole instead of
metallic weight: $G_2 = 0.57$, 1.25 and 2.60~eV$^2$ at 600, 800 and 1000~K. At 800~K ($m = 2.20\,\muB$) the gap is
0.42--0.53~eV. At 1000~K $\mu$ falls inside the thermally smeared valence edge, so no edge is resolved, but a gap minimum
survives. In no case did we find the metallic antiferromagnet reported for bulk CrN~\cite{bhobe2010,biswas2023}.

\subsection{Explicit N~$p$ states and the double counting}
\label{sec:dp}

\begin{figure}
\centering
\includegraphics[width=0.55\textwidth]{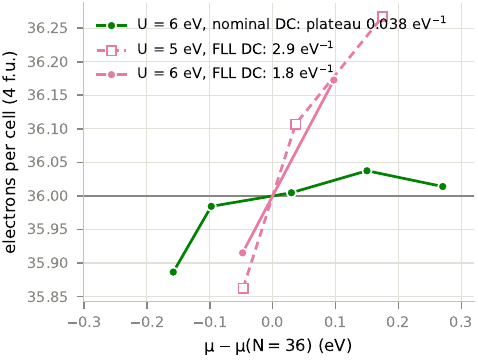}
\caption{\label{fig:dp}
$d+p$ model, cubic paramagnet at 300~K: electrons per cell versus $\mu$, each point a separate self-consistent DMFT run at
fixed $\mu$ with the double counting frozen. Nominal DC (green, $U = 6$~eV) shows a plateau; FLL DC at $U = 5$ (open
squares) and 6~eV (filled circles) is compressible. Slopes are given in the legend; the nominal-DC slope is fitted over $\mu = 1.40$--1.64~eV.
The zero of the horizontal axis, $\mu(N{=}36)$, is at 1.37~eV for the nominal DC and at $-0.96$ and $-1.06$~eV for the
FLL DC at $U = 5$ and 6~eV.}
\end{figure}

In a $d$-only model the gap is $d$--$d$ by construction. To test whether it survives explicit ligand states, we
repeated the cubic paramagnet at 300~K in the $d+p$ model. Because the $d+p$ Wannier functions are more compact
(section~\ref{sec:method}), the relevant $U$ is larger; we used $U = 5$--6~eV with $J = 0.94$~eV, without computing $U$ for
this model. Here the double counting matters, and we compared two common
choices.
The first is FLL evaluated at the DFT occupancy, $n_d^{\mathrm{DFT}} = 4.51$~\cite{anisimov1993,czyzyk1994}. The second is a ``nominal'' DC
evaluated at the formal $d^3$ occupancy~\cite{karolak2010,haule2014}. With the DC frozen, we ran the paramagnet at
several fixed $\mu$ and recorded the self-consistent electron number (figure~\ref{fig:dp}).

With the nominal DC at $U = 6$~eV, $N$ stays within 36.00--36.04 between $\mu = 1.40$ and 1.64~eV, with no weight at
$\mu$ ($\le 0.005$ per spin-orbital): an insulator with a charge gap of at least 0.24~eV. At $\mu = 1.27$~eV, $\mu$
reaches the \tg\ edge, and at 1.21~eV it lies inside the \tg\ band (supplementary material, table~S2). With the FLL DC the system is compressible:
2.9~eV$^{-1}$ per cell at $U = 5$~eV and 1.8~eV$^{-1}$ at 6~eV (from the $N = 35.9$ and 36.1
runs at each $U$), with \tg\ weight at $\mu$ of 0.05--0.14 per
spin-orbital. The converged $d$ occupancy is $n_d \approx 3.6$ with the nominal DC and $\approx 4.4$ with FLL. At
$U = 6$~eV the existence of the paramagnetic gap in the $d+p$ model therefore depends on the double counting, through
the $d$ occupancy it implies. The same issue is known from the transition-metal oxides~\cite{karolak2010,haule2014}.
With a nominal DC the explicit ligands preserve the $d$-only picture. With FLL they do not, even at $U = 6$~eV. Which DC
is appropriate for CrN is not settled here; the $d+p$ test shows that the insulator requires a $d$ occupancy near the
nominal value.
The nominal DC could not be tested at $U = 4$--5~eV: a severe sign problem (average sign 0.3--0.6) made those runs
unusable.

\section{Discussion}
\label{sec:discussion}

\textit{Paramagnetic phase.} The calculation reproduces the correlated paramagnetic insulator of bulk
CrN~\cite{bhobe2010} without disordered moments imposed by hand. The insulator is a \tg\ Mott state, and it does not
depend on the distortion or on temperature. Its gap magnitude is set by $U$. At the calibrated $U$ it equals, by
construction, the 0.7~eV optical gap of films~\cite{gall2002}, while the $\sim 70$~meV transport gap~\cite{bhobe2010} lies near
$U \approx 1.5$~eV, where the spectral gap of this model reaches the resolution of the continuation. The two experimental scales may measure different things: an optical
edge on one hand, and on the other a transport activation that could be set by native point defects~\cite{rojas2018}.

\textit{Order and lattice.} That AFM2 order appears only in the distorted cell, even at 150~K and with a seed as large
as the ordered exchange splitting, is consistent with the magnetic-stress picture of
references~\cite{filippetti1999,filippetti2000,biswas2023}, although the calculation shows only which fixed structure
supports the order, not that it drives the distortion. The claim is for the unstrained bulk structures. In strained films
the cubic symmetry is already broken: films on MgO(001) are tetragonal under 1.7\% in-plane tensile strain and order
antiferromagnetically without a detectable orthorhombic distortion~\cite{xu2026}. Their magnetic pattern has not been
determined. Biaxial strain is another symmetry-lowering field that can lift the exchange cancellation, so these films
are consistent with the picture that order needs a lowered symmetry, though not with the orthorhombic distortion as
the only route. A strained-cell calculation would test this directly.

\textit{The missing metal.} Single-site DMFT gives an exchange-split insulator in the ordered phase. It does so down to
$U = 1.5$~eV, at $J = 0.7$~eV and from a metallic seed, whereas bulk experiments find a metal~\cite{bhobe2010,
biswas2023}. That metal is itself unusual. In bulk samples the resistivity keeps a negative temperature coefficient
below \TN; the metallic character rests on its low-temperature scaling and on a weak Fermi edge in bulk-sensitive
photoemission, with little Cr-$3d$ weight at the Fermi level~\cite{bhobe2010}. The discrepancy is therefore between
our $\approx 0.5$~eV exchange gap and a low-density, disordered metal. Several ingredients absent from our treatment could close this gap. Nonlocal spin fluctuations would
lower the ordering temperature and the moment, both overestimated here, but they are not an obvious route to closing
a 0.5~eV exchange gap deep in the ordered phase. Explicit $p$--$d$ hybridization, which the $d+p$ test shows to matter for the
paramagnet, and charge self-consistency, which we did not include, may change the ordered state as well. We did not run
the ordered phase in the $d+p$ model, where the nominal DC is usable only at $U = 6$~eV; it is the natural next test. A smaller effective $U$ would shrink the gap, but even at
$U = 1.5$~eV a gap remains. Finally, the measured metallicity may owe something to
off-stoichiometry. We cannot separate these possibilities here.

\textit{Limitations.} The interaction is calibrated, not computed. Because an optical onset lies at or above the
fundamental gap, matching the local spectral gap to it gives, if anything, an upper estimate of $U$, which biases the
calculation toward insulating states. Recent films place the lowest optical transition at about 0.35~eV and the
lowest electrical band gap at 0.15~eV~\cite{dinh2026optics,dinh2026transport}; matching the model gap to these values would require
$U$ between 1.5 and 2~eV (figure~\ref{fig:gapU}), where the \tg\ pole persists but the paramagnetic gap approaches the
resolution of the continuation (section~\ref{sec:pm}). The cubic cell was tested for order only at $U = 2$ and 3~eV. The calculation is single-site and one-shot, and free energies of competing
solutions were not computed. The experimental low-temperature $Pnma$ structure was used
at all temperatures. MaxEnt band edges carry analyzer
systematics of 0.1--0.2~eV, which we quote throughout. In the $d+p$ model the nominal DC was available only at
$U = 6$~eV.

\section{Conclusions}
\label{sec:conclusions}

We have presented a DFT+DMFT study of CrN across structure, magnetic order and temperature. We find AFM2 order only
in the distorted $Pnma$ cell; the cubic cell relaxes to the paramagnet at 150 and 300~K, below and above the experimental
\TN, and at equal volume. The paramagnet is a \tg\ Mott insulator, with a Mott pole in the \tg\ self-energy, a gap nearly
independent of structure and temperature, and insulating behavior for every $U$ from 2 to 4.5~eV studied. With explicit ligand
states the gap survives for a nominal, but not an FLL, double counting. The ordered phase is an exchange-split
insulator with coherent majority-spin quasiparticles. Single-site DMFT thus accounts for the paramagnetic Mott state
and is consistent with the magnetic-stress picture of the ordering. The metallic antiferromagnet of bulk CrN lies beyond it.

\ack{Computations were performed on the high-performance computing cluster of the Universidad de Costa Rica.

AI disclosure: during this work the authors used Claude Code (Anthropic; Claude Opus models) to write and run the job,
analysis and plotting scripts, to search the literature, and to draft and edit the manuscript text, and other large
language models (Gemini, GPT, Kimi, DeepSeek, GLM and Qwen) to critique drafts. The authors reviewed, validated and
critically assessed all AI-assisted outputs and take full responsibility for the content of the manuscript.}

\roles{T~Rojas~Solorzano: conceptualization, methodology, investigation, formal analysis, visualization,
writing~--~original draft, writing~--~review \& editing. R~Thorat: conceptualization, formal analysis,
writing~--~original draft, writing~--~review \& editing.}

\data{The data that support the findings of this article, including the DMFT input files, the analysis scripts and the
per-run results summarized in the supplementary material, are available from the authors upon reasonable request.}

\suppdata{Supplementary material (PDF): the paramagnetic spectra versus temperature (figure~S1), the self-consistent
electron number at fixed $\mu$ in the $d$-only (table~S1) and $d+p$ (table~S2) models, and the per-run results of every
$d$-only calculation (table~S3).}

\bibliographystyle{iopart-num}
\bibliography{references}

\end{document}